%% file: main.tex
\documentclass[aps,prl,reprint,floatfix,raggedbottom,nobalancelastpage,superscriptaddress,longbibliography]{revtex4-2}
\usepackage{amsmath,amssymb,graphicx,microtype}
\usepackage[hidelinks]{hyperref}
\usepackage{ifpdf}
\ifpdf
  \usepackage{eso-pic}
  \pdfpageattr{/Rotate 0}
\fi
\newcommand{\av}[1]{\langle #1\rangle}
\newcommand{\smsec}[1]{S#1}
\newcommand{\smsub}[1]{S#1}
\begin{document}
\title{Thermal Machian Mobility in Fracton--Dipole Matter}
\author{Bin Huang}
\email{huangbin26@mails.ucas.ac.cn}
\affiliation{Institute of Theoretical Physics, Chinese Academy of Sciences, Beijing 100190, China}
\affiliation{University of Chinese Academy of Sciences, Beijing 100049, China}
\date{December 8, 2026}
\begin{abstract}
A shared diffusive polarization field can suppress isolated motion while enabling cooperative transport under exact dipole conservation. We demonstrate this mechanism in a one-dimensional bit-gated gas, where each carrier hop writes compensating polarization into a field of diffusivity \(r\). Polarization return limits isolated mean-square displacement to order \(\sqrt{rt}\), eliminating isolated dc mobility. Transfer across empty gaps generates relative dc mobility proportional to \(1/h\) at large separation \(h\), with the fixed-contact dc response approaching a classical Machian inverse-inertia Laplacian. This thermal Machian mobility accelerates encounters at product equilibrium, yielding kinetic attraction without thermodynamic binding. At low density \(\rho\), passing and single-file tracers share a logarithmically enhanced variance \(V(t;\rho)\sim(1/3)\rho rt\ln[1/(r\rho^3t)]\) along \(rt\propto\rho^{-\beta}\) with \(2\le\beta<3\). Passing recovers normal self-diffusion (\(D_s\asymp r\rho\)) even when contact hops are slowed by a fixed positive factor, whereas single-file transport remains subdiffusive. In dc linear response, the passing gas has zero common conductivity and carries species counterflow under differential forcing.
\end{abstract}
\maketitle

\begin{figure}[!t]
\centering
\ifpdf
\includegraphics[width=\columnwidth]{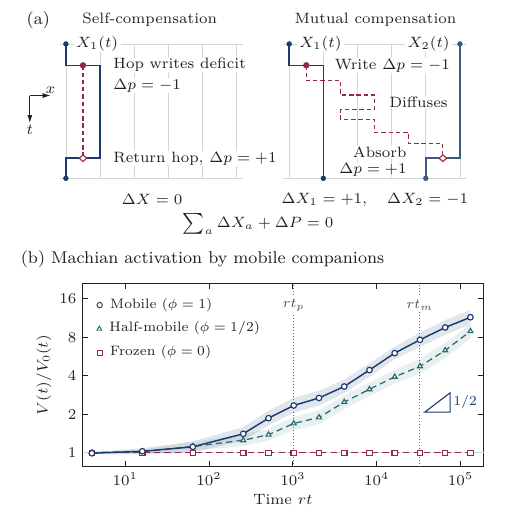}
\else
\includegraphics[width=\columnwidth]{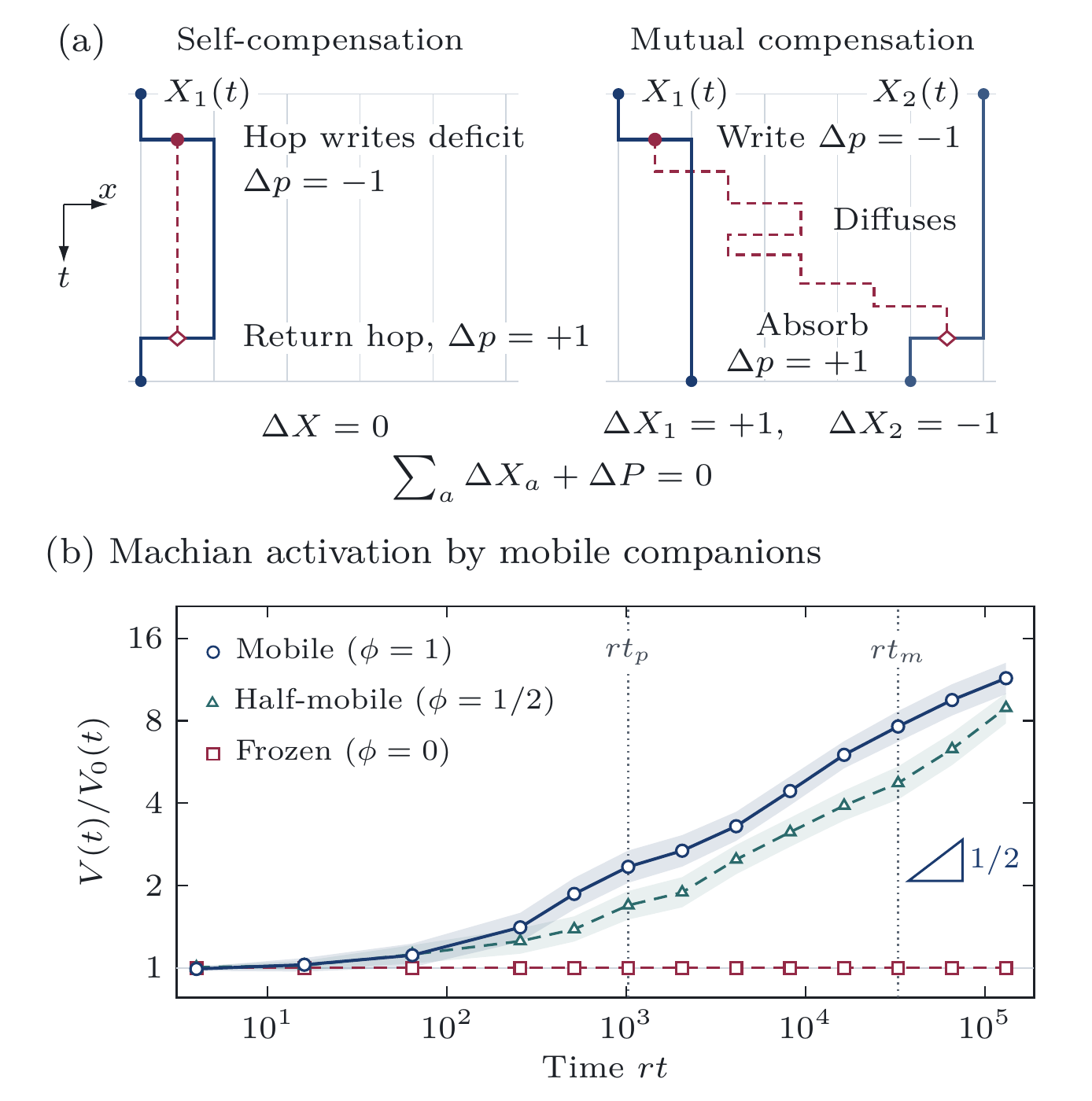}
\fi
\caption{Emergent relational mobility. (a) Under exact total-dipole conservation, a polarization deficit (dashed) returns from creation (circle) to self-annihilation (diamond) or diffuses across empty space to a companion, enabling opposite displacements. (b) Ensemble MSD relative to the isolated tracer, \(V(t)/V_0(t)\), on a ring (\(L=2048,\rho=1/32,\nu=r\)) at mobile soft-core fractions \(\phi=1,1/2,0\): 95\% joint-resampling bands (128 independent coupled blocks), \(\phi=1\) scales \(rt_p=\rho^{-2},rt_m=\rho^{-3}\) (dotted), and long-time reference slope \(1/2\) (\(V_{\rm SC}/V_0\propto t^{1/2}\)).}
\label{fig:mob}
\end{figure}

A proton moving along a water wire reorients the molecules that gate subsequent hops~\cite{chou}, a memory effect in ice conduction~\cite{jaccard}. Spin-ice monopoles leave trails that other monopoles can disrupt~\cite{pei}. Can the memory that hinders an isolated carrier help two carriers move under exact dipole conservation? In our bit-gated gas, each hop writes a compensating polarization step into a diffusive field. A returning step favors reversal. If the step reaches a companion across empty space, an opposite hop lets both carriers retain their displacements [Fig.~\ref{fig:mob}(a)].

Quantum dipole exchange~\cite{pretko,thermal,sous,boesl} and separation-dependent inertia in Machian Hamiltonians~\cite{mach,attract,babbar,phase,liquid,continuum_fractons,machian_entanglement} provide routes to cooperative motion under dipole constraints. Stochastic pair forces can also enhance tracer diffusion in active media~\cite{alston}. In our reversible gas at product equilibrium, a diffusive polarization field couples carriers across gaps beyond the range of direct dipole-conserving moves~\cite{han,morningstar,pozderac}. Polarization return eliminates isolated dc mobility, while transfer across a large gap \(h\) gives fixed contacts a relative mobility proportional to \(1/h\). We call this dissipative response \emph{thermal Machian mobility}. It accelerates encounters without thermodynamic binding and gives passing and single-file gases the same leading logarithmic enhancement. Passing restores normal self-diffusion, whereas a single-file tracer remains subdiffusive. Dipole conservation constrains collective hydrodynamics~\cite{gromov,feldmeier2020,gps,zhou} and forbids common dc transport in our gas. A weak differential drive nevertheless sustains species counterflow in the passing gas.

\textit{I. Microscopic origin of relational mobility.---}
We introduce a \emph{bit-gated gas} on a unit lattice, with a binary gate \(p_i\in\{0,1\}\) on each bond \((i,i+1)\). Each carrier hops right across bond \((i,i+1)\) at rate \(\nu/2\) when \(p_i=1\), flipping it to \(0\); when \(p_i=0\), the reverse hop at rate \(\nu/2\) per carrier restores \(1\). Adjacent gates exchange per bond at rate \(r\), even across empty space; without carrier hops, the gate dynamics reduces to a symmetric simple exclusion process on the bonds. Keeping these gate rules in both gases isolates the effect of passing: soft-core (SC) carriers can share sites, whereas hard-core (HC) carriers require a vacant destination. Detailed balance gives independent fair gates and Poisson (SC) or Bernoulli (HC) occupations \(n_i\) of mean \(\rho\).

Set \(E_i=p_i-\tfrac12\), with susceptibility \(\chi=\av{E_i^2}=\tfrac14\). The local balances use signed rightward material and polarization currents \(dJ_i,dH_i\):

\begin{equation}
\begin{aligned}
 q_i&=n_i-(\partial_-E)_i, & dn_i&=-(\partial_-dJ)_i,\\
 dE_i&=-dJ_i-(\partial_-dH)_i, & dq_i&=(\partial_-^2dH)_i ,
\end{aligned}
\label{eq:charge}
\end{equation}

where \((\partial_- f)_i=f_i-f_{i-1}\). Writing \(dE_i=-dJ_i\) on the crossed bond cancels the endpoint density changes in \(\partial_-E\), converting orbital displacement into intrinsic polarization while leaving the composite charge \(q_i\) unchanged site by site. Adjacent gate exchanges redistribute \(q\) in quadrupolar increments. This separation between material and charge transport realizes a dissipative intrinsic-dipole sector~\cite{gps}.

For unwrapped displacements \(Y_a=X_a(t)-X_a(0)\), define \(V_m(t;\rho)=\av{Y_a^2}_m\) and \(D_s^m=\lim_{t\to\infty}V_m/(2t)\) (\(m=\mathrm{SC},\mathrm{HC}\)), taking the volume limit first at fixed \(\nu/r>0\) throughout (Sec.~\smsec{1}~\cite{supp}). For a tracer that remains mobile, independently retaining a mobile fraction \(\phi\) of its SC companions gives a mobile companion density \(\phi\rho\), since frozen companions neither obstruct hops nor write polarization. Figure~\ref{fig:mob}(b) shows that mobile companions enhance tracer motion and that freezing all companions recovers isolated dynamics.

Dipole conservation still constrains the total displacement. For a finite configuration on the line, summing Eq.~\eqref{eq:charge} by parts gives the conserved total dipole \(\sum_i i q_i=\sum_a X_a+P\), where \(P=\sum_iE_i\); on a ring of length \(L\), the same balance gives \(Q_{\rm tot}=\sum_aY_a=P(0)-P(t)\). Thus

\begin{equation}
 L^{-1}\av{Q_{\rm tot}^2(t)}=2[\chi-L^{-1}\av{P(t)P(0)}]\le 2\chi ,
\label{eq:cut-current}
\end{equation}
since \(\av{P(t)P(0)}\ge0\) by reversibility. With no linear growth of this variance, the common Einstein conductivity \(\sigma_{\rm common}\) vanishes at dc. Opposing displacements can still grow.

\begin{figure}[!t]
\centering
\ifpdf
\includegraphics[width=\columnwidth]{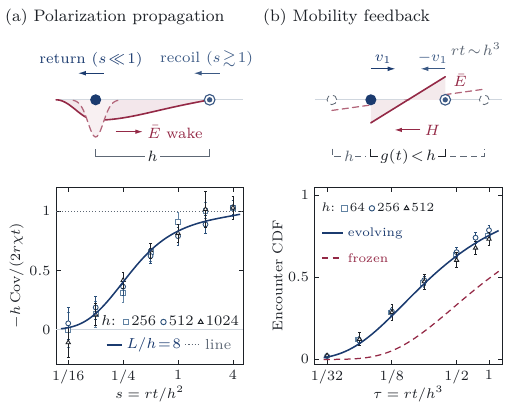}
\else
\includegraphics[width=\columnwidth]{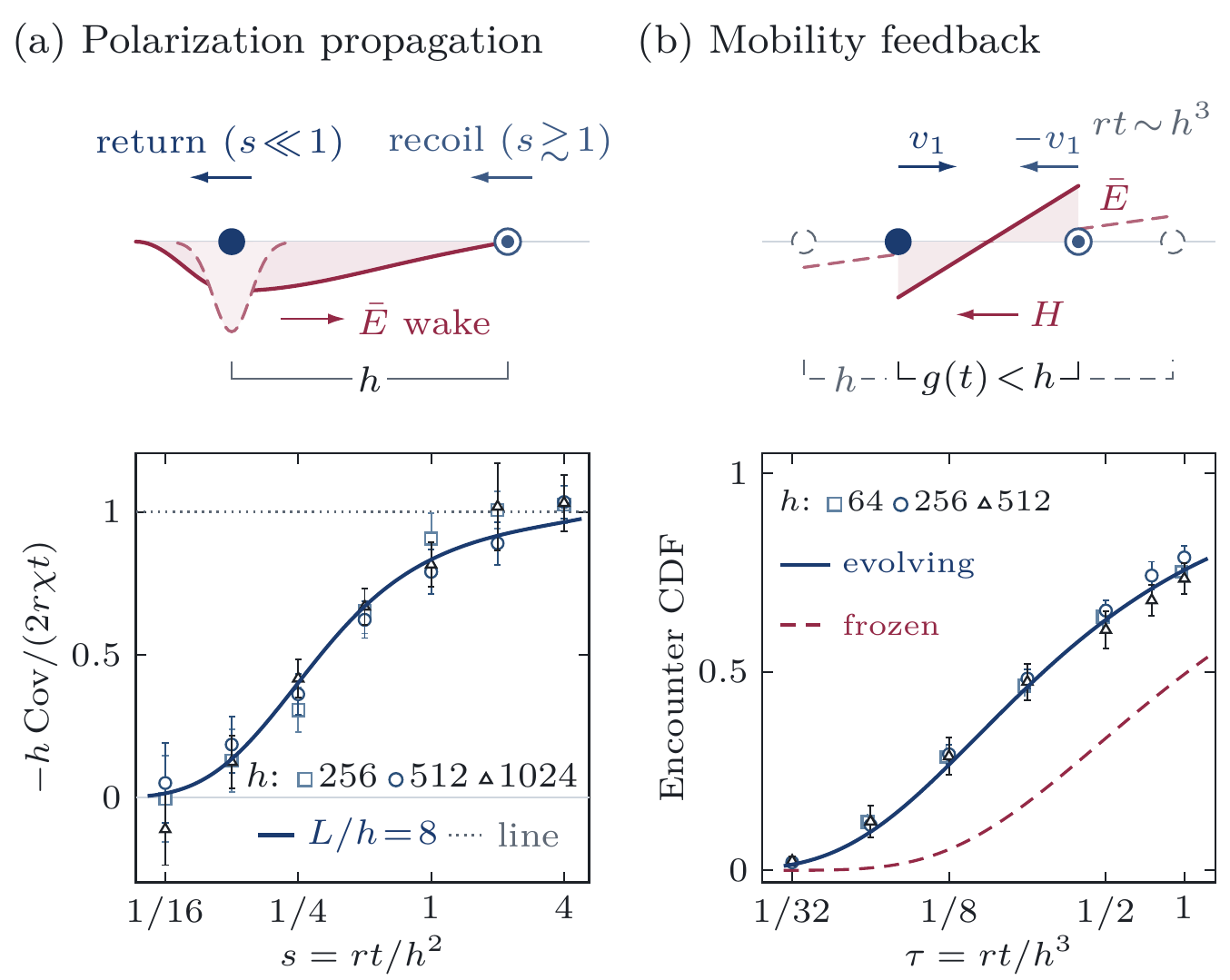}
\fi
\caption{Polarization transmission and mobility feedback (\(\nu=r\)). (a) Anticovariance across \(h=256,512,1024\) (\(L/h=8\)); solid: two-arc curve \(C_8(s)=[\Phi(s)+7\Phi(s/49)]/s\); dotted: infinite-line quasistatic limit. (b) Shorter gaps carry steeper polarization ramps under equal drive; encounter CDF with evolving and frozen mobility references at \(L/h=16\), and an \(h=64\) control at \(L/h=32\). Bars: pointwise 95\% independent-block intervals.}
\label{fig:exit}
\end{figure}

\textit{II. Diffusive impedance and Machian transport modes.---}
A hop writes a polarization step that can return repeatedly to its source. In one dimension the diffusion kernel at the source decays as \(t^{-1/2}\), so its time integral diverges: sustaining an isolated current continually builds up opposing polarization. To see how a companion relieves this return impedance, fix distinct contacts \(X_a\) on a line as a slowly evolving reference. Linearizing the gate-weighted rates \((\nu/2)(\tfrac12\pm\bar E)e^{\pm F_a/2}\) under thermal-unit forces \(F_a\) couples contact velocities \(v_a\) to mean polarization \(\bar E(x,t)\) (\(\mu_0=\nu\chi\), \(\bar E(x,0)=0\)),
\begin{equation}
 v_a=\mu_0F_a+\nu\bar E(X_a,t),\quad
 \partial_t\bar E=r\partial_x^2\bar E-\sum_a v_a\delta(x-X_a).
\label{eq:contacts}
\end{equation}
At Laplace frequency \(\zeta\), eliminating \(\bar E\) gives \(\widehat{\mathbf v}=\mathsf M(\zeta)\widehat{\mathbf F}\), with diffusive impedance~\cite{warburg1899,randles,warburg,grebenkov} in series with the bare contact resistance,
\begin{equation}
 (\mathsf G_\zeta)_{ab}=\frac{e^{-|X_a-X_b|\sqrt{\zeta/r}}}{2\sqrt{r\zeta}},\quad
 \mathsf M^{-1}=\mu_0^{-1}\mathsf I+\chi^{-1}\mathsf G_\zeta .
\label{eq:response}
\end{equation}
As in tracer--field drag~\cite{demery10,demery11}, the return field \(-\mathsf G_\zeta\widehat{\mathbf v}\) couples each contact to its past current and those at other contacts. Fluctuation--dissipation relates the same response to the fixed-contact integrated-current covariance \(\mathsf C_{\rm fix}(t)\),
\begin{equation}
 \hat{\mathsf C}_{\rm fix}(\zeta)=\frac{2}{\zeta^2}\mathsf M(\zeta).
\label{eq:fdt}
\end{equation}

For an isolated contact, the diagonal return in Eq.~\eqref{eq:response} dominates the bare resistance, giving a mobility \(2\chi\sqrt{r\zeta}\) at leading order. The moving singleton has the same leading response, giving \(V_0(t)\sim2\sqrt{rt/\pi}\) independently of \(\nu\). Its dc immobility reflects the recurring polarization, as in return-based fracton localization~\cite{pai}. For several contacts, \(\mathsf G_\zeta\) has the same divergent term \(1/(2\sqrt{r\zeta})\) in every entry. Currents that sum to zero cancel this divergence. They can exchange polarization across the intervening gaps without feeding a growing cloud outside. In a stationary gap of length \(h_a=X_{a+1}-X_a\), diffusion makes \(\bar E\) linear with flux \(-r[\bar E(X_{a+1})-\bar E(X_a)]/h_a\), so flux balance at the contacts gives \(\mathbf v=-\chi^{-1}\mathsf L(\mathbf X)\bar{\mathbf E}(\mathbf X)\). With contact difference matrix \(\mathsf D\) [\((\mathsf D\mathbf z)_a=z_{a+1}-z_a\)],
\begin{equation}
\begin{aligned}
 \mathsf L(\mathbf X)&=\mathsf D^{\mathsf T}\operatorname{diag}(r\chi/h_a)\mathsf D,\\
 \mathsf M(0)&=(\mathsf I+\mu_0^{-1}\mathsf L(\mathbf X))^{-1}\mathsf L(\mathbf X) .
\end{aligned}
\label{eq:network}
\end{equation}

The bare resistance maps each Laplacian eigenvalue \(\lambda\) to \(\lambda/(1+\lambda/\mu_0)\). The common dc mobility vanishes and the \(N-1\) relative modes conduct. For \(h_a\gg\ell_c=2r/\nu\), the field nearly cancels the applied force at each contact, \(\bar E(X_a)\simeq-\chi F_a\). Then \(\mathsf M(0)\simeq\mathsf L(\mathbf X)\) has the operator structure of a Machian inverse inertia~\cite{attract,liquid}. For two fixed point contacts in Eq.~\eqref{eq:contacts}, the normalized modes \((1,\pm1)/\sqrt2\) have \(\mathcal M_+(\zeta,h)\sim\chi\sqrt{r\zeta}\) as \(\zeta\downarrow0\) and \(\mathcal M_-(0,h)=2r\chi/(h+\ell_c)\). The latter comes from the gap resistance in series with the contact resistance.

A field fluctuation crosses a gap on scale \(h^2/r\), whereas gap diffusivity of order \(r\chi/h\) reorganizes the gap on scale \(h^3/r\). At large \(h\), the field couples moving carriers well before their separation changes.

The off-diagonal response and fluctuation--dissipation predict recoil as polarization arrives; on the line, a moving pair obeys the same law as \(h\to\infty\) at fixed \(s\),
\begin{equation}
 -\frac{h\,\mathrm{Cov}(Y_1,Y_2)}{2r\chi t}\longrightarrow\frac{\Phi(s)}{s}\qquad (s=rt/h^2).
\label{eq:prop}
\end{equation}

In the absorbing-gap representation, a polarization step emitted into an empty gap reaches the companion with probability \(1/h\) after a conditional transit time \(\Theta h^2/r\) of mean \(\av{\Theta}=1/6\). Recoil accumulates only after arrival, giving \(\Phi(s)=\av{\max(s-\Theta,0)}\). The ratio \(\Phi(s)/s\) rises from zero to unity as polarization transmission establishes quasistatic recoil [Fig.~\ref{fig:exit}(a)]. Between propagation and reorganization, the individual variance is \(2r\chi t/h\) to leading order in both gases, with subleading centroid motion. The displacements anticorrelate, unlike those in ordinary repulsive single files~\cite{majumdar,poncet,ooshida} (Secs.~\smsub{2.1}--\smsub{2.3}).

\textit{III. Kinetics of a self-reorganizing transport network.---}
Relative motion changes the gaps that set the mobility matrix \(\mathsf L(\mathbf X)\). In an adiabatic description at \(h_a\gg\ell_c\) on \(X_1<\cdots<X_N\), detailed balance at uniform positional equilibrium fixes the probability current to \(-\mathsf L(\mathbf X)\nabla_{\mathbf X}\mathcal P_N\), hence
\begin{equation}
 \partial_t\mathcal P_N
 =\nabla_{\mathbf X}\cdot\bigl[\mathsf L(\mathbf X)\nabla_{\mathbf X}\mathcal P_N\bigr].
\label{eq:many-fp}
\end{equation}

The microscopic limit on the cubic reorganization time scale is controlled for a pair. The gap \(g=X_2-X_1\) projects onto the relative mode with diffusivity \(2\mathcal M_-\). As the initial gap \(h\to\infty\) at fixed \(\nu/r>0\) and \(\tau=rt/h^3\), the fixed-time and first-exit laws of \(g/h\) converge to those of the gap diffusion. In physical units,
\begin{equation}
 \partial_t\mathcal P=\partial_g\!\left[\frac{4r\chi}{|g|}\partial_g\mathcal P\right],
\label{eq:gap-gen}
\end{equation}

with transmitting (SC) or reflecting (HC) contact and a common law for \(|g|\); the \(N\ge3\) adiabatic closure across colliding gaps remains open (Sec.~\smsub{3.1}). At uniform positional equilibrium, detailed balance fixes the It\^o drift to the diffusivity gradient, \(-4r\chi\,\operatorname{sgn}(g)/g^2\) (\(g\ne0\)), which points toward contact. This configuration-dependent diffusion produces \emph{kinetic attraction without thermodynamic binding}. Fragmented circuits exhibit a different, entropic mechanism~\cite{fengskinner}. This attraction nearly doubles the predicted encounter probability at \(\tau=1/2\) (\(0.631\) versus \(0.333\) for frozen mobility), as supported by the microscopic dynamics [Fig.~\ref{fig:exit}(b)].

\begin{figure*}[!t]
\centering
\ifpdf
\includegraphics[width=\textwidth]{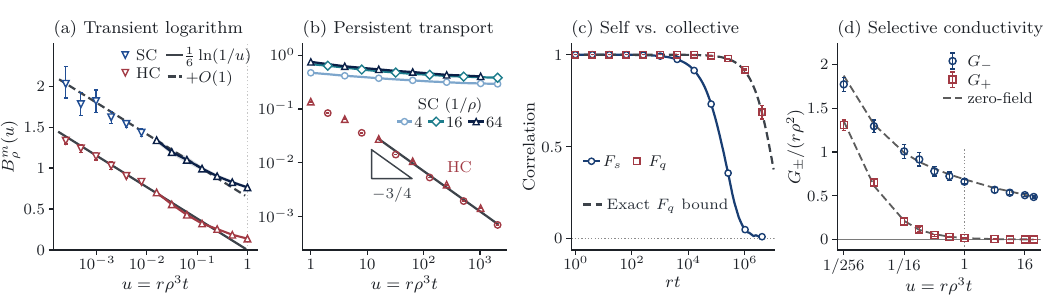}
\else
\includegraphics[width=\textwidth]{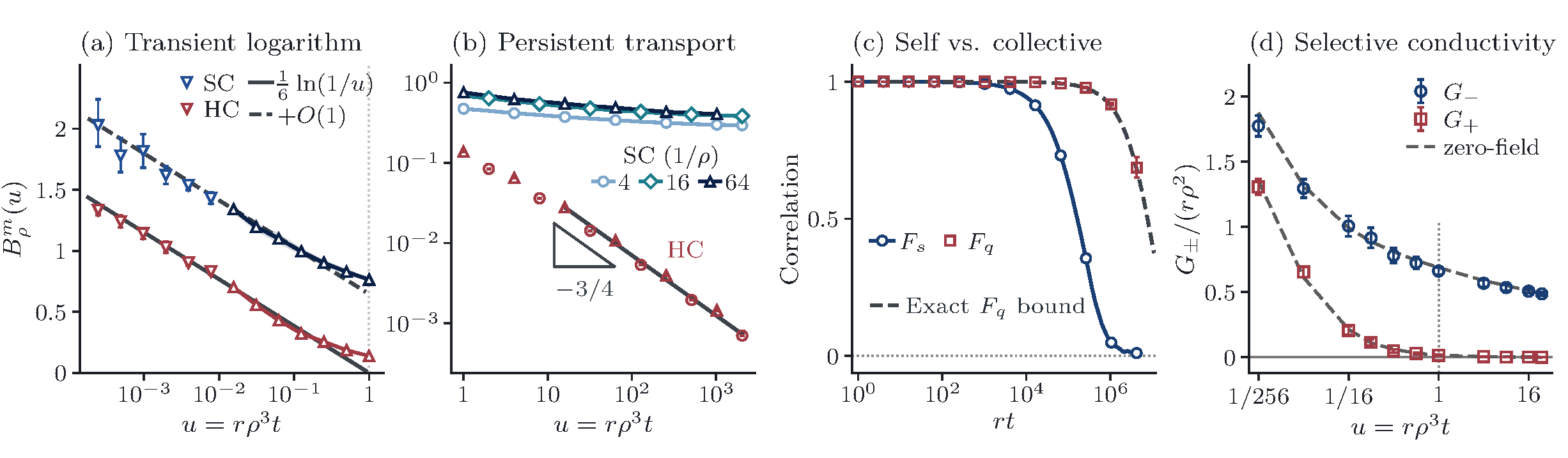}
\fi
\caption{Many-body transport and channel separation (\(\nu=r\)). (a) \(B_\rho^m(u)=V_m/(2r\rho t)\) over \(u=r\rho^3t\in[\rho,1]\) (\(t\ge t_p\)): triangles at \(u=\rho\) (\(t_p\), \(1/\rho=128\text{--}4096\), \(N=16\)) and matched \(1/\rho=64\) (\(N=64\)) SC/HC series; solid \(\tfrac16\ln(1/u)\) [Eq.~\eqref{eq:harmonic}] and dashed \(+O(1)\) empirical offset guide anchored to the \(1/\rho=64\) SC value at \(t_p\). (b) \(u\in[1,2048]\): SC (\(1/\rho=4,16,64\); \(N=256,256,128\)), HC (\(1/\rho=4,64\); \(N=128\), matching shapes), and the HC prediction from Eq.~\eqref{eq:hc-hydro} at \(\rho=1/4\), in \(B_\rho^{\rm HC}\) units (solid gray). (c) SC self and charge correlations (\(2\pi/k=512,\rho=1/16,L=2048\)) through \(rt=2^{22}\); dashed: exact \(F_q\) lower bound. (d) Equimolar SC (\(\rho=1/16,L=2048\)) under \(F_A=F=1/256\), \(F_B=\pm F\), with \(G_\pm=(\bar J_A\pm\bar J_B)/F\), where \(\bar J_\alpha\) is the time-averaged current density of species \(\alpha\); dashed: matched zero-field responses. Bands/bars: pointwise 95\% independent-block intervals.}
\label{fig:gas}
\end{figure*}

In a dilute gas the two adjacent gaps contribute \(r\chi(h_-^{-1}+h_+^{-1})\) to the tagged mobility. The diffusive reach first spans the mean spacing at \(t_p=(r\rho^2)^{-1}\), before that spacing reorganizes at \(t_m=(r\rho^3)^{-1}\). In between, gaps with \((rt)^{1/3}\ll h\ll\rho^{-1}\) have transferred polarization while retaining their initial lengths. Shorter gaps have already reorganized, cutting off their initial-spacing contribution. Wider gaps have exponentially small equilibrium weight in \(\rho h\). Multiplying the two-sided Poisson/Bernoulli gap weight \(2\rho\,dh\) by the Ohmic variance \(2r\chi t/h\) gives equal weight per logarithmic interval:
\begin{equation}
 V_m(t;\rho)\sim 4\chi\rho rt\int_{(rt)^{1/3}}^{1/\rho}\frac{dh}{h}
 =\frac{4\chi}{3}\rho rt\ln\!\frac{1}{r\rho^3t}.
\label{eq:harmonic}
\end{equation}

Microscopic variational bounds establish Eq.~\eqref{eq:harmonic}, including its exact prefactor, independently of Eq.~\eqref{eq:many-fp} along \(rt=u_\beta\rho^{-\beta}\) as \(\rho\downarrow0\) for fixed \(u_\beta>0\) and \(2\le\beta<3\) (End Matter~A). With scaled running diffusivity \(B_\rho^m(u)=V_m(t;\rho)/(2r\rho t)\) and \(u=t/t_m=r\rho^3t\), Eq.~\eqref{eq:harmonic} reads \(B_\rho^m(u)\sim(2\chi/3)\ln(1/u)=\tfrac16\ln(1/u)\) along these scaling paths (\(\chi=1/4\)) in both gases (\(V_{\rm HC}/V_{\rm SC}\to1\)). Figure~\ref{fig:gas}(a) exhibits the shared logarithmic enhancement. Endpoint rank reassignment largely removes the excess SC variance at \(t_p\), separating the contribution of label rearrangement from the cooperative enhancement common to both gases (Sec.~\smsub{3.3}).

{\samepage
\textit{IV. Persistent Machian mobility and selective transport.---}
The transient logarithm in Eq.~\eqref{eq:harmonic} sums active gaps across \((rt)^{1/3}\ll h\ll\rho^{-1}\), even in a single file. Persistent self-diffusion requires relative excursions to accumulate across the mean spacing \(\rho^{-1}\) on the reorganization time \(t_m=(r\rho^3)^{-1}\), suggesting \(D_s\asymp\rho^{-2}/t_m=r\rho\) when passing is allowed.

In SC, compensated label exchanges swap two carriers across a gap \(g\) while restoring polarization. The cubic reorganization time \(g^3/r\) motivates a variational comparison process with series gap resistances proportional to \((g+1)^3\), yielding a dc lower bound controlled by the equilibrium third moment of gap lengths. A complementary upper bound from a polarization-dressed group centroid absorbs local relative excursions and rules out any residual logarithm, whereas preserved rank order in HC prevents overtaking:
\begin{equation}
 D_s^{\rm SC}(\rho)\asymp r\rho\ (\rho\downarrow0),\qquad
 D_s^{\rm HC}(\rho)=0\ (0<\rho<1),
\label{eq:dc}
\end{equation}
with \(D_s^{\rm SC}(\rho)>0\) at all \(\rho>0\); both Eq.~\eqref{eq:harmonic} and \(D_s^{\rm SC}\asymp r\rho\) persist under fixed \(0<\varepsilon\le1\) scaling of multi-occupancy hop rates (End Matter~A).\par}

Thus the logarithm drops out of persistent transport, \(V_{\rm SC}(t_p;\rho)/(2t_pD_s^{\rm SC})\asymp\ln(1/\rho)\), while at \(u=1\) both gases reach the mean-spacing scale, \(V_m(t_m;\rho)\asymp\rho^{-2}\) [\(B_\rho^m(1)\asymp1\)]. By concavity of \(V_{\rm SC}(t)\), \(B_\rho^{\rm SC}(u)\) decreases monotonically with \(u\) yet stays bounded between \(D_s^{\rm SC}/(r\rho)\) and \(B_\rho^{\rm SC}(1)\), giving \(B_\rho^{\rm SC}(u)\asymp1\) uniformly for \(u\ge1\) at low density.

Fixed rank relates HC tracer displacement to integrated material current across a cut, \(\rho Y_a\simeq Q_{\rm cut}\) on hydrodynamic scales~\cite{arratia,kollmann,demasi,grabsch}. At long wavelengths density and charge share the slow mode by Eq.~\eqref{eq:charge}, where charge changes through two derivatives of the polarization exchange current. For long-wavelength fluctuations in local equilibrium, the fast field relaxes at rate \(\nu\chi_n\) to \(\bar E\simeq(\chi/\chi_n)\partial_x n\), where \(\chi_n=\operatorname{Var}(n_i)\) is \(\rho\) in SC and \(\rho(1-\rho)\) in HC. Inserting \(\bar E\) into Eq.~\eqref{eq:charge} gives~\cite{gps}
\begin{equation}
 \partial_t q\simeq-D_4\partial_x^4 q,\qquad D_4=r\chi/\chi_n .
\label{eq:quartic}
\end{equation}

Extrapolating the quartic clock to \(k\sim\rho\) gives the pair reorganization scale \(t_m/\chi\). The resulting cut-current fluctuations yield the local-equilibrium HC prediction~\cite{meerson} (End Matter~B)
\begin{equation}
 V_{\rm HC}(t;\rho)\simeq
 \frac{2\Gamma(3/4)}{\pi}\frac{\chi_n}{\rho^2}(D_4t)^{1/4}.
\label{eq:hc-hydro}
\end{equation}

The independent microscopic rank-height bound \(V_{\rm HC}\le C\rho^{-5/4}(rt)^{1/4}\) holds for \(rt\ge\rho^{-3}\), \(0<\rho<1\) (End Matter~B), establishing \(D_s^{\rm HC}=0\). Together with \(V_{\rm SC}\ge2tD_s^{\rm SC}\gtrsim r\rho t\), it yields \(V_{\rm HC}/V_{\rm SC}\lesssim u^{-3/4}\) uniformly for \(u\ge1\) at low density. Figure~\ref{fig:gas}(b) illustrates this bifurcation. The scaled diffusivity \(B_\rho^{\rm SC}\) remains of order unity, while the HC data approach the \(u^{-3/4}\) decay and local-equilibrium amplitude predicted by Eq.~\eqref{eq:hc-hydro} as the relaxation length \((D_4t)^{1/4}\) spans more particles (Sec.~\smsub{4.4}).

How can passing carriers diffuse normally when Eq.~\eqref{eq:cut-current} forbids any steady common current? Because each material hop leaves \(q_i\) unchanged, compensated label exchanges can transport particle identities without requiring comparable relaxation of the collective charge profile. At fixed \(\rho>0\), the tracer moves a distance \(k^{-1}\) on the diffusive time scale \((D_s^{\rm SC}k^2)^{-1}\) with \(k^2V_{\rm SC}\to2\) as \(k\to0\), whereas the normalized correlation \(F_q=\av{q_k(t)q_k^*(0)}/\av{|q_k|^2}\) of the charge Fourier mode \(q_k\) stays close to unity for \(t=o(k^{-4})\) by the exact spectral bound (End Matter~B). At \(rt=2^{20}\), the self correlation \(F_s=\av{e^{ikY_a}}\) has decayed to about \(0.05\), while \(F_q\simeq0.92\) [Fig.~\ref{fig:gas}(c)], closely tracked by the collective density correlation.

Equation~\eqref{eq:cut-current} bounds the total variance per unit length, forcing the growing SC self term \(\rho V_{\rm SC}\) to be canceled by the summed distinct covariance per unit length, \(S_{\rm distinct}=-\rho V_{\rm SC}+O(1)\). The inverse Haven ratio \(\sigma_{\rm common}/(\rho D_s^{\rm SC})\) thus vanishes~\cite{murch,jain83}. The irreversible hyperuniform Oslo model exhibits a related separation of self and collective transport~\cite{oslo}. Under independent species coloring with fractions \(x_\alpha\)~\cite{krajnik24,krajnik_pre}, distinct-particle covariances carry weight \(x_\alpha x_\gamma\), and their cancellation against the self term fixes the dc Onsager matrix~\cite{onsager45,krishna97} (End Matter~B):
\begin{equation}
 L_{\alpha\gamma}=\rho D_s^{\rm SC}(x_\alpha\delta_{\alpha\gamma}-x_\alpha x_\gamma).
\label{eq:onsager}
\end{equation}

For two mechanically identical species of fractions \(x\) and \(1-x\), Eq.~\eqref{eq:onsager} gives pure counterflow, \(J_A=-J_B=\rho D_s^{\rm SC}x(1-x)(F_A-F_B)\). Common forcing performs only conservative work \(-F\Delta P\) within each sector, whereas differential forcing drives closed label-exchange cycles with net relative winding. In the equimolar normalization of Fig.~\ref{fig:gas}(d), \(G_+^{\rm dc}=0\), \(G_-^{\rm dc}=\rho D_s^{\rm SC}\asymp r\rho^2\), and the equilibrium linear responses satisfy \(G_+^{(0)}(t)/G_-^{(0)}(t)\lesssim\rho/u\) (\(u\ge1\)). Weak-drive simulations track the parameter-free equilibrium predictions and resolve a greater than 400-fold separation between counterflow and common response at \(u=16\) [Fig.~\ref{fig:gas}(d), Sec.~\smsub{4.3}].

{\samepage
\textit{Discussion.---}
Our results show how a diffusive polarization field converts return memory that suppresses isolated motion into cooperative relational mobility governing both encounters and dilute many-body transport. Particle passing then accumulates this cooperative motion into persistent self-diffusion and counterflow without lifting collective dipole constraints.\par}

In a dipole-compensating medium with bare polarization relaxation rate \(rk^z\) and finite susceptibility \(\chi\), the single-contact return impedance diverges for \(d\le z\) (Sec.~\smsub{2.1}). For diffusive polarization (\(z=2\)), this gives logarithmic subdiffusion in \(d=2\) and finite isolated dc diffusivity in \(d\ge3\). An \(N\)-contact current mode has finite infrared dissipation if its lowest nonzero multipole order \(p\) satisfies \(2p>z-d\). Opposite pairs (\(p=1\)) thus suffice on \(0<z-d<2\) with \(\mathcal M_-\asymp r\chi/h^{z-d}\) (giving a marginal active-gap logarithm in 1D precisely at \(z=2\)), while \(z-d\ge2\) requires higher-order multiplets such as the three-contact quadrupolar mode \((1,-2,1)\) in a 1D quartic medium (\(z=4\)).

Static relational mobility does not, however, guarantee adiabatic mobile-carrier dynamics above \(d=2\): in a 3D quartic medium (\(d=3,z=4\)), fixed contacts retain \(\mathcal M_-\asymp r\chi/h\), yet the reorganization-to-propagation time ratio scales as \(h^{2-d}/\chi\) independently of \(z\), so slower mediation extends singular return and the fixed-contact description loses adiabatic self-consistency.

In one dimension with diffusive polarization, a finite lifetime \(t_{\rm leak}\) screens return beyond \(\ell_{\rm leak}=\sqrt{rt_{\rm leak}}\), giving an isolated diffusivity of order \(\chi\sqrt{r/t_{\rm leak}}\) in the screened-response estimate. Pre-contact anticorrelations persist for \(t_{\rm leak}\gg h^2/r\). When \(t_{\rm leak}\gg t_m\), the window \(t_m\ll t\ll t_{\rm leak}\) allows counterflow to develop before appreciable leakage. These lifetime windows guide tests in matter--gauge and dipole-conserving simulators~\cite{yang,adler,walk} coupled to a diffusive medium. Beyond linear response, how steady currents reshape the mobility network remains open.

\paragraph*{Data availability.}
{\samepage
The accompanying numerical reproducibility archive provides reduced data tables, SHA-256 block receipts, and plotting and audit scripts (Secs.~\smsub{2.4}, \smsub{3.1}--\smsub{3.3}, \smsub{4.3}, and \smsub{4.4}); raw clock-block trajectories are available upon reasonable request.\par}

\paragraph*{AI Use Disclosure.}
{\samepage
GPT-6.2 (OpenAI, via ChatGPT and Codex) and Gemini 4 Neon (Google DeepMind) were used to assist with theoretical exploration, analytical derivations, proof development, numerical implementation and analysis, and manuscript preparation. The author directed the research, evaluated the AI-assisted results through analytical and numerical checks, reviewed the manuscript, and takes full responsibility for its scientific content.\par}

\bibliography{main}

\onecolumngrid
\clearpage
\section*{End Matter}
\twocolumngrid
\raggedbottom
\input{end_matter}
\newcommand{\AppendSupplementPdf}{%
\onecolumngrid\clearpage
\null\clearpage
\pdfpageattr{/Rotate 0}
\pdfximage{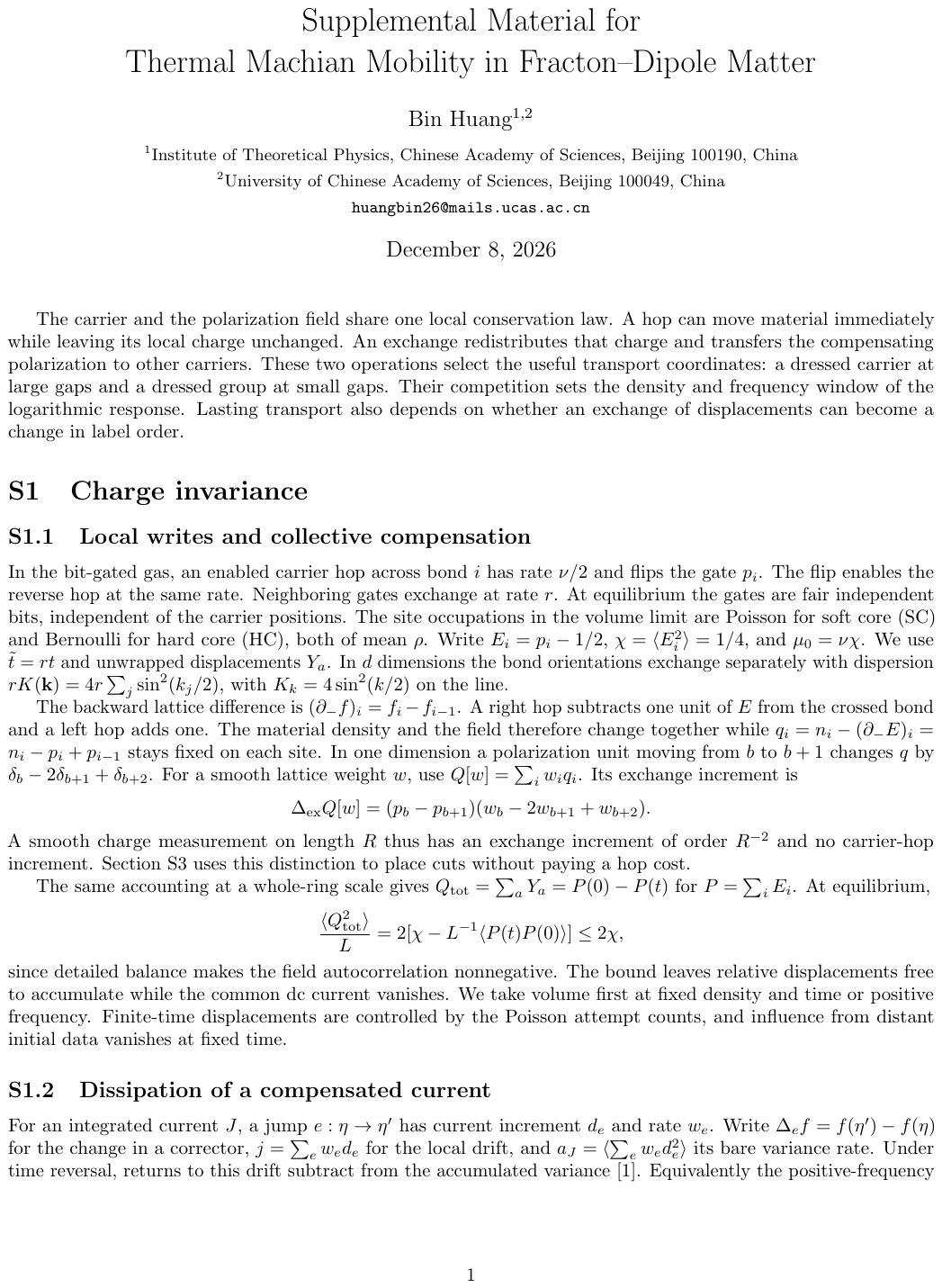}
\edef\smpages{\the\pdflastximagepages}
\newcount\smpage
\smpage=1
\loop
  \thispagestyle{empty}%
  \AddToShipoutPictureFG*{\AtPageLowerLeft{\includegraphics[page=\the\smpage,width=\paperwidth,height=\paperheight]{Supplemental_Material.pdf}}}%
  \null\clearpage
  \advance\smpage by 1
\ifnum\smpage<\smpages
\repeat
\thispagestyle{empty}%
\AddToShipoutPictureFG*{\AtPageLowerLeft{\includegraphics[page=\smpages,width=\paperwidth,height=\paperheight]{Supplemental_Material.pdf}}}%
}
\ifpdf
  \AppendSupplementPdf
\else
  \section*{Supplemental Material}
  The complete Supplemental Material begins on page 9 of the
  \href{https://arxiv.org/pdf/2612.04203\#page=9}{combined PDF}.
\fi
\end{document}

%% file: end_matter.tex
\textit{A. Transient and persistent tracer transport.---}
For a jump \(e:\eta\to\eta'\), let \(w_e\) be its rate, \(d_e\) the tag displacement, and
\(\Delta_e f=f(\eta')-f(\eta)\) the change in a configuration-dependent corrector. The variational mobility is
\begin{equation}
 \begin{split}
 \mathcal D_m(\zeta;\rho)&=\frac{\zeta^2}{2}\int_0^\infty e^{-\zeta t}V_m(t;\rho)\,dt\\
 &=\inf_f\left\{\frac12\av{\sum_e w_e(d_e+\Delta_e f)^2}
 +\zeta\av{f^2}\right\}.
 \end{split}
 \label{eq:variation}
\end{equation}
With \(X_0\) the tag position, \(X_0+f\) is the dressed position. Its increments determine the jump cost.

\smallskip\noindent\emph{Scale selection and the logarithm.}
Absorbing a relative excursion of size \(h\) incurs a frequency cost of
order \(\zeta h^2\). Balancing it with the Ohmic cost \(r\chi/h\) of a
unit polarization drop selects \(R\asymp(r\chi/\zeta)^{1/3}\).
At \(\zeta=r\lambda\rho^\beta\) use \(R=\rho^{-\beta/3}\),
\(\ell=\rho^{-1}\), and \(\Lambda_\rho=\ln(1/\rho)\).
For the lower bound, retain carrier hops only within isolated two-carrier cells.
At fixed positions, averaging over the equilibrium gates gives \(f_0=\av{f}_E\) and
\(a_f(b)=\av{E_bf}_E/\chi\). Subtracting the two projected right hops
selects a unit contrast because only the tag carries \(d_e=1\). Across
a gap \(h=v-u\) the field cost satisfies
\begin{equation*}
 r\chi\sum_{b=u}^{v-1}|\nabla a_f(b)|^2
 \ge\frac{r\chi}{h}|a_f(v)-a_f(u)|^2 .
\end{equation*}
On \(R\Lambda_\rho^2\le h\le\ell/\Lambda_\rho^2\), the hop cost and
frequency penalty control the error in the averaged contrast, forcing
the leading Ohmic cost.

For the upper bound, let \(N_{\le i}\) count carriers through site \(i\)
in an unwrapped rank lift. The height \(Z_i=N_{\le i}-p_i\) has
increments \(q_i=Z_i-Z_{i-1}\) and is invariant under a material hop.
This allows a separated tag to use a charge-anchored ramp \(X_0+E[A]\),
with \(E[A]=\sum_bA_bE_b\), and a close group to use a charge-defined
centroid (SM Fig.~S1). A smooth switch preserves the corrected position
on collar-protected edges with typical bits, including passage where
the centroid has full weight. Linear ramps realize \(r\chi/h\).
The centroid and switch exchange costs are \(O(r\rho)\) and
\(O(r\rho\ell/R^2)\), with subleading readjustment and exceptional-edge
costs. The frequency penalty is \(O(\zeta[\ell+\rho R^3])=O(r\rho)\).
Both bounds thus give \(2r\chi\rho\ln(\ell/R)\) to leading order, from
the gap weight \(\rho\,dh\) on each side of the tag (Sec.~\smsub{3.2}).
For fixed \(\lambda,\nu/r>0\) and \(2\le\beta<3\),
\begin{equation}
 \frac{\mathcal D_m(r\lambda\rho^\beta;\rho)}{r\rho\Lambda_\rho}
 \longrightarrow 2\chi(1-\beta/3).
 \label{eq:em-dilute}
\end{equation}
Set \(u_\beta=r\rho^\beta t\) and
\(U_\rho(u_\beta)=V_m(u_\beta\rho^{-\beta}/r;\rho)/\allowbreak(\rho^{1-\beta}\Lambda_\rho)\).
The left side is \(\tfrac{\lambda^2}{2}\int_0^\infty e^{-\lambda u_\beta}U_\rho(u_\beta)\,du_\beta\).
Concavity and the bound at \(\lambda=1\) give compactness on \(u_\beta>0\)
and an envelope \(C\max(1,u_\beta)\). Laplace uniqueness yields
\(U_\rho(u_\beta)\to4\chi(1-\beta/3)u_\beta\), giving Eq.~\eqref{eq:harmonic}.

\smallskip\noindent\emph{Persistent transport.}
In SC, \(g\) balanced steps transpose two labels across a gap \(g\),
restoring polarization with zero total displacement. Successive
transpositions take a tag across the gas and define a reference walk
that can wind around the ring. Averaging the two hop orders bounds
the squared step increment by the projected hop costs plus \(d_b\)
times the field-gradient cost, where \(d_b\) is the active-bond
separation. Cauchy--Schwarz over \(g\) steps gives a comparison
with swap rate \(\kappa/[n_i n_j(g+1)^3]\) per pair of endpoint labels,
where \(\kappa=c\min(r,\nu/2)\) for small fixed \(c>0\).
Accounting for endpoint multiplicities, the load per microscopic channel
is controlled by \((d_b+1)\sum_{g\ge d_b+1}g^{-2}=O(1)\).
Thus \(\mathcal E_{\rm ref}(f_0)\le\mathcal E_{\rm tag}(f)\) (Sec.~\smsub{4.1}).

At fixed occupations, the tag weight \(n_i/N\) and the sum over
partners give arc conductance \(c_j=\kappa/[N(g_j+1)^3]\).
The corrected increments telescope to \(\sum_j u_j=L\), giving
\begin{equation*}
 D_{\rm ref}(n)=\min_{\sum_j u_j=L}\sum_j c_j u_j^2
 =\frac{L^2}{\sum_j c_j^{-1}}=\frac{\kappa L^2}{N\sum_j(g_j+1)^3}.
\end{equation*}
On the ring, \(V_{\rm SC}(t)/(2t)\) bounds the dc limit, which is at
least \(\av{D_{\rm ref}(n)}\). With \(p_{\rm occ}=1-e^{-\rho}\),
the geometric gap law and Jensen's inequality on the reciprocal
resistance give, after taking volume first,
\begin{equation*}
 D_s^{\rm SC}(\rho)\ge
 \frac{\kappa p_{\rm occ}^2}{\rho(6+p_{\rm occ}^2+p_{\rm occ}^3)}.
\end{equation*}
This lower bound is positive for all \(\rho>0\) and scales as
\(\kappa\rho/6\) in the dilute limit.

At dc the frequency penalty vanishes. Empty collars define a smooth
group centroid \(X_{\rm cen}=X_0+\psi\) at \(R_{\rm dc}=\lceil1/\rho\rceil\).
The offset \(\psi\) absorbs local relative excursions. A profile
\(a_{\mathcal B}\) following the centroid derivatives dresses its motion,
giving \(X_0+f=X_{\rm cen}+E[a_{\mathcal B}]\). The tail of the group span and
its occupation moments bound the exchange and residual hop costs by
\(O(r/R_{\rm dc})\) and \(O(\nu/R_{\rm dc})\). Removing the search cutoff
after the volume limit and then taking dc gives
\(D_s^{\rm SC}\lesssim(r+\nu)\rho\) at low density~\cite{kv,kclg} (Sec.~\smsub{4.1}).
Together the bounds give \(D_s^{\rm SC}\asymp r\rho\) at fixed \(\nu/r>0\).

\smallskip\noindent\emph{Contact rates and the mean-spacing clock.}
A fixed factor \(0<\varepsilon\le1\) on hops across bonds of total
occupation at least two preserves reversibility. Edge comparison gives
\(\varepsilon D_s^{\rm SC}\le D_s^{(\varepsilon)}\le D_s^{\rm SC}\).
The finite-frequency upper trial and the unchanged isolated-pair
lower bound preserve Eq.~\eqref{eq:em-dilute} (Sec.~\smsub{3.2}).
At \(\zeta=r\rho^3\), gaps of order \(1/\rho\) give \(\mathcal D_m\gtrsim r\rho\).
The SC centroid costs \(O(r\rho)\) including its frequency penalty,
and the HC bound below controls the HC variance. The time-domain
comparison gives \(V_m(t_m;\rho)\asymp\rho^{-2}\) (Sec.~\smsub{4.2}).

\begin{samepage}
\medskip\noindent\textit{B. Collective hydrodynamics and selective transport.---}
\emph{Collective fluctuations.}
For \(O,O'\in\{n,q,E\}\), let \(O_k=L^{-1/2}\sum_j e^{-ikj}\delta O_j\) and \(C_{OO'}=\av{O_k^*(0)O'_k(t)}\). Set \(F_O=C_{OO}(k,t)/C_{OO}(k,0)\).\par
\end{samepage}
The local-equilibrium material current is \(J=-\nu\chi\,\partial_xn+\nu\chi_n\bar E\). The leading fast and slow rates at small \(k\) are \(\nu\chi_n\) and \(D_4k^4\) (Sec.~\smsub{4.2}).
On the slow clock the fast polarization follows the density gradient,
\(\bar E\simeq(\chi/\chi_n)\partial_x n\). The equilibrium exchange variance \(2r\chi\) per bond and unit time gives
\(H=-r\partial_x\bar E+\sqrt{2r\chi}\,\xi\), with standard space-time white noise \(\xi\).
Material hops leave \(q\) unchanged. Hop noise enters via the fast field at higher gradient order.

Inserting \(H\) into \(\partial_tq=\partial_x^2H\) gives
\begin{equation*}
 \partial_t\delta q\simeq -D_4\partial_x^4\delta q
 +\sqrt{2r\chi}\,\partial_x^2\xi .
\end{equation*}
Here \(D_4\chi_n=r\chi\), so the stationary long-wave variance is \(\chi_n\). In equilibrium \(C_{qq}(k,t)\simeq\chi_n e^{-D_4k^4t}\) on the quartic clock. The gradient in \(q=n-\partial_x E\) gives \(C_{nn}\simeq C_{qq}\) at leading order.

\emph{Single-file fluctuations.}
For HC in equilibrium on the line, fixed order gives \(\rho Y_{\rm tag}\simeq Q_{\rm cut}\), the integrated material current across a cut. For the cut-current profile \(Q_{\rm cut}(x,t)\), continuity gives \(Q_{{\rm cut},k}=\Delta_t n_k/(-ik)\) for \(k\ne0\). The uniform current \(Q_{\rm tot}/L\) vanishes in mean square as volume tends to infinity by Eq.~\eqref{eq:cut-current}. Thus for a single cut in linear fluctuating hydrodynamics,
\begin{equation*}
 \av{Q_{\rm cut}^2}\simeq 2\chi_n\int_{\mathbb R}
 \frac{dk}{2\pi}\frac{1-e^{-D_4k^4t}}{k^2}
 =\frac{2\Gamma(3/4)}{\pi}\chi_n(D_4t)^{1/4}.
\end{equation*}
Both equilibrium initial fluctuations and exchange noise contribute.
With the susceptibility and diffusivity of Ref.~\cite{meerson}, the coefficient
agrees with its annealed cut-current amplitude. Dividing by \(\rho^2\)
gives Eq.~\eqref{eq:hc-hydro} in the long-wave regime
\(\rho(D_4t)^{1/4}\gg1\) (Sec.~\smsub{4.2}).

\smallskip\noindent\emph{Microscopic rank-height bound.}
Fix \(N_{\le X_0-1}=0\) and \(N_{\le X_0}=1\) so the tag is \(X_{(1)}=X_0\). The rank height \(Z_i=N_{\le i}-p_i\) is invariant under every HC material hop. Box-averaging \(\bar Z_i=(2R+1)^{-1}\sum_{|j-i|\le R}Z_j\) at \(R=\lceil1/\rho\rceil\) and taking a smooth decreasing step \(G_W(z)=G(z/W)\) across \(O(W)\) ranks gives the hop-invariant trial \(X_0+f=\sum_i[G_W(\bar Z_i)-1_{i<0}]\). A gate exchange shifts only the two outer box averages \(A,B\), by
\(+d,-d\) with \(d=(p_b-p_{b+1})/(2R+1)\).

The corrected-coordinate increment is
\begin{equation*}
 \int_0^d [G_W'(A+v)-G_W'(B-v)]\,dv .
\end{equation*}
The opposite shifts cancel the part from a constant \(G_W'\).
The residual is \(O((1+N_b)/(RW^2))\), where \(N_b\) counts nearby
carriers within \(2R+2\) of the exchange bond. Conditional on the length of a specified gap, sites beyond its endpoints
have independent Bernoulli occupations, so \(1+N_b\) has a bounded
conditional second moment at \(\rho R=O(1)\). The \(O(W)\) active
gaps span \(O(W/\rho)\) bonds in mean, giving the exchange cost \(O(r\rho/W^3)\). Bracketing the corrected
coordinate by weighted ranks gives \(\zeta\av{f^2}=O(\zeta W/\rho^2)\).
Optimizing \(W\asymp(r\rho^3/\zeta)^{1/4}\) bounds \(\mathcal D_{\rm HC}\) in Eq.~\eqref{eq:variation}.
Concavity gives
\((1-e^{-1})V_{\rm HC}(t)/(2t)\le\mathcal D_{\rm HC}(1/t)\)
(Sec.~\smsub{1.2}). Thus \(V_{\rm HC}(t;\rho)\le C\rho^{-5/4}(rt)^{1/4}\)
for \(rt\ge\rho^{-3}\), and \(D_s^{\rm HC}(\rho)=0\) (Sec.~\smsub{4.2}).

\smallskip\noindent\emph{Exact collective constraints.}
For \(k\ne0\), constant-rate exchange gives \(-{\cal L}q_k=rK_k(q_k-n_k)\) with \(K_k=4\sin^2(k/2)\). Self-adjointness then gives
\begin{equation}
 C_{nn}=\left(1+\frac{\partial_t}{rK_k}\right)^2 C_{qq}.
 \label{eq:em-spectra}
\end{equation}
In the volume limit \(C_{qq}(k,0)=\chi_n+\chi K_k\) and \(\av{q_k^*(-{\cal L})q_k}=r\chi K_k^2\). These identities also hold on canonical SC rings at nonzero \(k\), with \(\chi_n=\rho\). By reversibility \(F_q\) is a Laplace average over
nonnegative decay rates, so Jensen's inequality gives
\begin{equation}
 F_q(k,t)\ge \exp\!\left[-\frac{r\chi K_k^2t}{\chi_n+\chi K_k}\right].
 \label{eq:charge-bound}
\end{equation}
For \(x_\lambda=\lambda/(rK_k)\), the charge spectral measure \(d\Sigma_q\) has \(\int x_\lambda\,d\Sigma_q=\int x_\lambda^2\,d\Sigma_q=\chi K_k\), by the exchange identity and \(\av{|q_k-n_k|^2}=\chi K_k\). Equation~\eqref{eq:em-spectra} gives the weight \((1-x_\lambda)^2\) for \(C_{nn}\), hence
\begin{equation*}
 \chi_n(F_n-F_q)=\chi K_k F_q
  +\int (x_\lambda^2-2x_\lambda)e^{-\lambda t}\,d\Sigma_q .
\end{equation*}
The two moments and \(0\le F_q\le1\) give \(|F_n-F_q|\le2\chi K_k/\chi_n\). At fixed density, \(F_n,F_q\to1\) for \(t=o(k^{-4})\).

\smallskip\noindent\emph{Independent coloring.}
In \(Q_\alpha=\sum_a I_{a\alpha}Y_a\), independent color indicators at fixed paths give weights \(x_\alpha x_\gamma\) for distinct labels and \(x_\alpha\delta_{\alpha\gamma}\) for the same label. Thus
\begin{equation*}
\begin{split}
 \frac{\av{Q_\alpha Q_\gamma}}{2Lt}
 &=\frac{\rho V_{\rm SC}}{2t}
     (x_\alpha\delta_{\alpha\gamma}-x_\alpha x_\gamma)\\
 &\quad +x_\alpha x_\gamma\frac{\av{Q_{\rm tot}^2}}{2Lt}.
\end{split}
\end{equation*}
The common term decays by Eq.~\eqref{eq:cut-current}, which bounds \(\av{Q_{\rm tot}^2}/(2Lt)\le\chi/t\). The volume-first limit gives Eq.~\eqref{eq:onsager}. For two equally abundant species,
\(G_+^{(0)}\le\chi/t\) and \(G_-^{(0)}=\rho V_{\rm SC}/(2t)\ge\rho D_s^{\rm SC}\).
Their ratio is bounded by \(\chi/(t\rho D_s^{\rm SC})\), which scales as \(\rho/u\) at low density.